# Scoping Literature for Review: The Good, the Bad, and the Ugly Boolean Search Strategies

Quynh-Anh Hoang [1] (0009-0003-7897-7196), Anh-Duc Hoang[2, 3]* (0000-0002-0862-6724)

[1] School of Child Development Sciences, Hanoi National University of Education, Hanoi 100000, Vietnam

[2] RMIT University Vietnam, Ho Chi Minh City 700000, Vietnam; [3] VIASM Center for Teaching and Learning Innovation, Hanoi 100000, Vietnam

* Corresponding author: Anh-Duc Hoang, Email: ducha.hoang@gmail.com

**Abstract:**

The search strategy is the methodological foundation of any literature review, yet it remains one of the most under-reported and under-scrutinized components of review research. Poorly constructed Boolean queries can compromise an entire review by missing relevant studies, introducing irrelevant noise, or producing results that cannot be reproduced. This essay addresses the gap between the centrality of search strategies to review quality and the limited practical guidance available for researchers constructing them. It first illustrates the consequences of poor search design by comparing good, bad, and ugly Boolean search strategies applied to the same research topic. The paper then introduces the FILTER protocol, a six-step guideline for constructing rigorous Boolean search strategies for systematic reviews, scoping reviews, bibliometric reviews, and meta-analyses, demonstrating how the emphasis across steps varies by review purpose. Overall, this commentary addresses critical but often overlooked issues, including search field selection, cross-database field code equivalence, database-specific technical constraints, language and geographic bias, temporal scope decisions, and the emerging challenge of validating AI-generated search strings. By providing structured, actionable guidelines grounded in the existing literature on search strategy quality, this guideline equips researchers, peer reviewers, and research methods educators with a practical tool to improve the rigor and transparency of literature searching.

# 1. Introduction

Literature reviews serve as the foundation of scholarly inquiry across disciplines, synthesizing existing knowledge to identify gaps, establish theoretical frameworks, and guide future research (Grant & Booth, 2009). Whether conducted as systematic reviews, scoping reviews, bibliometric analyses, or meta-analyses, the quality of any review is fundamentally bound by the quality of its search strategy (vom Brocke et al., 2009). A poorly designed search can miss critical studies, cause systematic bias, or produce a corpus that does not represent the true state of knowledge on a topic. Despite this, the search strategy remains one of the most neglected aspects of review methodology (Roundtree et al., 2009).

Evidence of this neglect is substantial. (Farooq et al., 2023) assessed the quality of search strategies in bibliometric studies in business and economics and found that most studies failed to report their strategies adequately, particularly regarding keyword selection, use of Boolean operators, and synonym coverage. They recommended a "crisscross" strategy to improve the ability to find relevant literature. Similarly, Schoormann et al. (2018) examined information systems articles and found that only 13.72% adequately described their search strategies, leading them to propose design principles for software tools that support rigorous search construction. These findings echo earlier work by Yoshii et al. (2009), who found that the reporting of search strategies in Cochrane systematic reviews[1] was frequently incomplete, and by Sampson & McGowan (2006), who cataloged errors in published search strategies by type and frequency. Recently, Hoang (2025) introduced the VALOR framework (Verification, Alignment, Logging, Overview, Reproducibility) for evaluating bibliometric reviews and identified reproducibility of the search strategy as a critical but frequently unmet criterion.

In addition, two developments make this problem increasingly urgent. First, researchers are increasingly using large language models (LLMs) to draft Boolean search queries. While these tools can accelerate the search process, they introduce risks for which the field has not yet developed norms for managing: LLM-generated queries may contain hallucinated field codes that do not exist in the target database, synonym expansions that subtly shift the conceptual scope, or syntactic structures that appear sophisticated but are logically flawed. Without careful validation, the convenience of AI-assisted searching can mask fundamental errors in the search strategy. Second, language and geographic bias in search design remains a pervasive but rarely acknowledged concern. Searches conducted exclusively in English, or limited to databases with strong Anglo-American coverage, produce results that appear comprehensive but systematically exclude non-English scholarship (Singh et al., 2021), a bias that can distort the conclusions of any review.

[1] A Cochrane review is a systematic review of research in health care and health policy that is published in the Cochrane Database of Systematic reviews https://www.cochrane.org/authors/handbooks-and-manuals/handbook/current

This paper addresses the gap between the centrality of search strategies to review quality and the limited practical guidance available for constructing them. It makes two contributions. First, it illustrates the consequences of poor search design through comparative cases that contrast good, bad, and ugly Boolean strategies applied to the same research topic. Second, it introduces the FILTER framework, a six-step structured guideline (Frame, Identify, Link, Translate, Evaluate, Report) for constructing rigorous Boolean search strategies for systematic reviews, scoping reviews, bibliometric reviews, and meta-analyses. Throughout, the paper addresses critical issues including search field selection, cross-database equivalence, database-specific constraints, and the validation of AI-generated queries.

## 2. Boolean Logic in Literature Searching

Boolean logic, named after mathematician George Boole, provides the foundational framework for constructing search queries in academic databases (Grindlay & Karantana, 2018). Three primary operators govern how search terms are combined. The AND operator narrows a search by requiring that all terms be present in the retrieved records; for example, searching "feedback AND higher education" returns only records containing both concepts. The OR operator broadens a search by accepting records that contain any of the connected terms, making it essential for capturing synonyms and variant terms. The NOT operator excludes records containing a specified term, though its use requires caution, as it may inadvertently remove relevant studies that mention the excluded term in passing (Sampson et al., 2009).

Beyond these core operators, several additional search mechanisms shape query precision and recall. Truncation (typically denoted by an asterisk) allows a search to capture morphological variants of a term (e.g., "teach*" retrieves teaching, teacher, and teachers). Wildcards substitute for single characters within a word to accommodate spelling variations. Phrase searching (using quotation marks) ensures that multi-word terms are searched as exact sequences rather than individual words. Proximity operators (such as NEAR or W/n) retrieve records where terms appear within a specified number of words of each other, offering a middle ground between phrase searching and simple AND logic.

A crucial distinction exists between searching in specific fields and composite fields (Gusenbauer & Haddaway, 2020). Researchers can direct their search to particular parts of a record, such as the title (TI), abstract (AB), or author keywords (AK). Many databases also offer composite fields that bundle multiple individual fields into a single searchable unit. However, what a composite field includes varies across databases (Farooq et al., 2023), a point with significant methodological consequences that is addressed in detail in subsequent sections.

Boolean searching is the dominant method for literature retrieval in review research, but it is not the only approach (Scells et al., 2021). Ranked retrieval systems, common in web search engines, order results by estimated relevance rather than applying binary inclusion or exclusion criteria. Karimi et al. (2010) found that neither Boolean nor ranked retrieval alone achieved complete recall in biomedical systematic reviews, and that combining simplified Boolean queries with ranked retrieval outperformed either method individually. Citation-based searching, including both forward and backward citation tracking, offers another complementary approach. Hinde & Spackman (2015) demonstrated that bidirectional citation searching identified substantially more relevant papers than Boolean searching alone in a case study on cost-effectiveness thresholds. Mourão et al. (2020) further confirmed the superiority of hybrid strategies, finding that combining Boolean searching with snowballing consistently outperformed either method in isolation. These findings suggest that Boolean searching is most effective when understood as one component of a broader search ecosystem rather than as a self-sufficient method.

### ***Components of an Effective Boolean String***

Before examining what distinguishes good from poor search strategies, it is useful to identify the structural components that constitute an effective Boolean search string. A well-constructed query is an architecture in which each element serves a distinct function and interacts with other elements in predictable ways (Hausner et al., 2012).

**Concept blocks.** The highest-level structural unit of a Boolean query is the concept block: a parenthetical group of terms representing one distinct facet of the research question (Levy & J. Ellis, 2006). A well-formed query generally contains two to four concept blocks; too few produce overly broad results, while too many suppress recall to the point where the resulting corpus becomes unrepresentatively narrow (Scells et al., 2020).

**Term population within blocks.** Each concept block contains a set of search terms: free-text keywords, their synonyms, controlled vocabulary terms (e.g., MeSH headings in PubMed, ERIC descriptors), and morphological variants captured through truncation (Farooq et al., 2023). The diversity of terms within a block determines the query's sensitivity to the vocabulary choices of different authors. A block containing only one or two terms is almost certainly under-specified and will miss studies that use alternative terminology for the same concept (Sampson & McGowan, 2006).

**Intra-block connectors (OR)**. Terms within the same concept block are connected with OR, ensuring that any variant of the concept triggers a match (Grindlay & Karantana, 2018). For example, a feedback concept block might read: ("feedback" OR "formative assessment" OR "corrective feedback" OR "peer review"). Each OR-linked term expands the net without changing the conceptual scope of the block.

**Inter-block connectors (AND)**. Concept blocks are connected with AND, requiring that retrieved records address all facets of the research question simultaneously (Sampson et al., 2009). Each AND narrows the result set multiplicatively. The AND structure defines the intersection of concepts that constitutes the review's scope and is the primary mechanism for controlling precision.

**Parenthetical structure**. Parentheses enforce the intended operator precedence and make the query’s logical architecture visible and auditable (Franco et al., 2018). Proper nesting follows the pattern: (term1 OR term2 OR term3) AND (term4 OR term5 OR term6). Without explicit parentheses, default precedence rules (AND before OR in most databases) can produce results that differ fundamentally from the researcher's intent.

**Field code assignments**. Each block or individual term can be directed to specific database fields such as Title (TI), Abstract (AB), or Author Keywords (AK), or to composite fields such as Topic (TS) or TITLE-ABS-KEY (Ellegaard & Wallin, 2015). Different blocks within the same query may warrant different field assignments; for instance, a researcher might search a broad concept in the title only (to ensure centrality) while searching a narrower concept across broader fields (to ensure recall).

**Phrase markers, proximity operators, and truncation**. Phrase markers (quotation marks) lock multi-word terms into exact-sequence matching, preventing the database from treating each word independently (Hausner et al., 2015). Proximity operators (NEAR/n, W/n) offer a middle ground, requiring terms to appear within a specified word distance without demanding exact adjacency. Truncation symbols (typically an asterisk) appended to word stems capture morphological variants automatically (e.g., "technolog*" retrieves technology, technologies, and technological), while wildcards (typically ? or #) substitute for single characters to accommodate spelling variations (e.g., "organi?ation" retrieves both organisation and organization).

**Filters and limiters**. Sitting outside the Boolean string itself but functionally part of the search strategy, filters constrain results by metadata attributes: publication date range, language, document type, and source type (Donthu et al., 2021). These are structural decisions that shape the corpus as powerfully as the query terms and should be treated with the same deliberation and documented with the same transparency (Hoang, 2025).

Taken together, these components form the structural grammar of a Boolean search string. A query that is missing any component or that implements one incorrectly will produce results that deviate from the researcher's intent in ways that may not be immediately apparent. The comparative cases in the following section illustrate how specific structural failures manifest in practice, and the FILTER framework in Section 4 provides a step-by-step process for constructing queries, with each component addressed systematically.

## 3. The Good, the Bad, and the Ugly Search Strategies

To illustrate the practical consequences of search strategy decisions, this section presents comparative cases across four dimensions of search quality, each applied to the same research topic: technology-enhanced feedback in higher education. Each case contrasts three levels of practice: the ugly (fundamentally flawed), the bad (suboptimal but partially functional), and the good (methodologically rigorous). Research has shown that errors in search strategies are both common and consequential: Franco et al. (2018) identified problems in the search strategies of Cochrane reviews, while Faggion et al.

(2016) found widespread quality deficiencies in search strategies reported in stereotactic radiosurgery reviews. The cases below are selected to demonstrate how errors at different stages of search construction produce qualitatively different types of failure.

### *Keyword Selection and Synonym Coverage*

An under-specified query, such as TS=("digital feedback" AND "university"), misses the majority of relevant literature by relying on a single phrasing for each concept (ugly). A bloated query that adds loosely related terms such as "e-learning," "online education," "virtual classroom," and "educational technology" alongside the core feedback terms sacrifices precision by introducing records only tangentially related to the research question (bad). A well-calibrated query uses systematic synonym identification, what Farooq et al. (2023) termed the "crisscross" strategy, to develop a comprehensive but focused set of terms: ("feedback" OR "formative assessment" OR "corrective feedback" OR "peer review") AND ("higher education" OR "university" OR "tertiary education" OR "undergraduate") AND ("technology" OR "digital" OR "online" OR "computer-assisted") (good). The difference between these approaches is not merely quantitative; the ugly query produces a biased sample, the bad query buries relevant studies in noise, and the good query provides a defensible representation of the field (Ali & Usman, 2018).

### *Boolean Operator Logic and Query Architecture*

When parentheses are missing, or operators are misapplied, the logical meaning of a query changes fundamentally. A query structured as TS=(feedback OR formative assessment AND higher education) without parentheses retrieves all records mentioning "feedback" regardless of educational context, because AND takes precedence over OR in most databases (ugly). A syntactically correct but structurally suboptimal query that nests too many concept groups under AND, for example, intersecting five or six separate concept blocks, may achieve high precision but suppress recall to the point where the resulting corpus is unrepresentatively narrow (bad). (Sampson et al., 2009) identified correct use of Boolean operators and line-number logic as essential elements in their evidence-based checklist for peer review of electronic search strategies. A well-structured query groups synonyms within OR blocks and intersects distinct concepts with AND, using parentheses to make the logical structure explicit and verifiable (good).

### *Search Field Selection*

The choice of which database fields to search is a decision with substantial consequences that is often made without deliberation (Ellegaard & Wallin, 2015). Searching only the title field (TI) without justification misses papers where the target concept appears in the abstract or author keywords but not in the title, producing a corpus biased toward studies that foreground the concept in their titling conventions (ugly). Searching the Topic field (TS) in Web of Science without recognizing what it includes introduces a different problem. The TS field in Web of Science bundles Title, Abstract, Author Keywords, and Keywords Plus, the last of which is an algorithmically generated set of terms derived from the titles of cited references. Keywords Plus can substantially inflate results with tangentially related papers whose cited references happen to share terminology with the search query, introducing noise that the researcher may not recognize (bad). A rigorous approach involves making a deliberate, documented choice of search fields, for instance, decomposing TS into its component fields (TI OR AB OR AK) to exclude Keywords Plus when its algorithmic expansion introduces uncontrolled scope drift (good).

### *Database Adaptation and Reporting*

Searching a single database without justification or documentation limits both coverage and reproducibility (ugly). (Gusenbauer & Haddaway, 2020) evaluated the retrieval qualities of major academic search systems and demonstrated that no single database provides complete coverage for systematic reviews. Searching multiple databases using the same query string verbatim, without adapting for differences in syntax, field codes, or controlled vocabulary, produces results that are inconsistent in ways the researcher may not detect (bad). Adapting the query for each database, including mapping field codes, adjusting for controlled vocabulary differences (e.g., MeSH terms in PubMed versus ERIC descriptors), and documenting the complete query string, date of search, filters applied, and number of results per database, constitutes rigorous practice (good). Sampson et al. (2009) and Hoang (2025) both emphasized that transparent reporting of the search strategy is essential for reproducibility and quality assessment.

The above cases illustrate a common pattern: search strategy errors do not simply reduce the number of relevant results but change the composition of the resulting corpus in ways that can systematically distort the conclusions of a review. The FILTER framework presented in the following section provides a structured approach to avoiding these pitfalls.

# 4. The FILTER Framework: Guidelines for Constructing Boolean Search Strategies

The FILTER framework provides a six-step workflow for constructing Boolean search strategies that are rigorous, transparent, and reproducible. Each step addresses a distinct aspect of search design and builds on the preceding steps. While previous work has offered checklists for evaluating completed search strategies (Grindlay & Karantana, 2018; Gusenbauer & Haddaway, 2020; Hausner et al., 2012; Sampson et al., 2009) and design principles for search support tools (Cabezas-Clavijo et al., 2023; Li et al., 2020; Schoormann et al., 2018), the FILTER framework provides a sequential, action-oriented workflow that guides the construction process itself. The framework is intended to be applicable across disciplines and review types, with adaptations for specific review purposes.

## *Step 1: Frame*

The first step is to decompose the research question into distinct, searchable concepts (Levy & J. Ellis, 2006). Established frameworks provide structured approaches to this decomposition. The PICO framework (Population, Intervention, Comparison, Outcome) is widely used in health sciences (Richardson et al., 1995). The PEO framework (Population, Exposure, Outcome) is suited to observational research. The SPIDER framework (Sample, Phenomenon of Interest, Design, Evaluation, Research type) accommodates qualitative and mixed-methods research. Regardless of the framework chosen, the goal is to identify the minimum number of concept groups that, when intersected, define the scope of the review. Over-decomposition, splitting the research question into too many narrow concept groups, restricts recall excessively. Under-decomposition, using too few or too broad concept groups, produces an unmanageable volume of results.

**Date range and temporal scope.** The choice of date range is a search parameter that should be treated as a deliberate framing decision rather than an afterthought (Donthu et al., 2021). Arbitrary date restrictions (e.g., "the last 10 years") without methodological justification can exclude foundational studies or distort the developmental trajectory of a field (Hoang, 2025; Öztürk et al., 2024). For systematic reviews aiming for exhaustive coverage, an unrestricted date range is generally appropriate. For scoping reviews focused on recent developments, a bounded range may be defensible but should be explicitly justified. For bibliometric reviews, the start date fundamentally shapes the narrative of a field’s evolution. In all cases, the rationale for the chosen date range must be stated and tied to the research question.

**Language scope.** Researchers should decide at the outset whether to limit the search to English-language publications, include multilingual sources, or target specific language communities (Singh et al., 2021). An English-only search is sometimes defensible, for instance, when the phenomenon under study is specific to Anglophone educational contexts, but it should never be treated as a default assumption. Language restrictions carry different consequences depending on the review type. In systematic reviews, excluding non-English studies threatens the comprehensiveness of the evidence base. In bibliometric reviews, it produces a landscape that may appear global but in reality, reflects English-language publishing patterns, potentially marginalizing entire regional research traditions.

### *Step 2: Identify*

Once the research question has been decomposed into concept groups, the next step is to identify a comprehensive set of search terms for each concept (Hausner et al., 2012, 2015). This involves moving beyond the obvious terms to capture the full range of vocabulary used in the literature to describe each concept. Several strategies support systematic term identification.

The crisscross strategy, recommended by Farooq et al. (2023), involves using initial search results to identify additional relevant terms, which are then incorporated into a revised query and rerun. This iterative process continues until no new relevant terms emerge. Consulting database-specific thesauri and controlled vocabularies (e.g., MeSH in PubMed, ERIC descriptors) ensures that standardized terms are included alongside free-text terms. Harvesting keywords from known relevant articles, a technique sometimes called "pearl growing" (Hinde & Spackman, 2015), provides another source of domain-specific terminology. Truncation should be used strategically to capture morphological variants without introducing excessive noise (Hausner et al., 2015); for example, "assess*" captures assessment, assessing, and assessed, but also assessor and assessable, which may or may not be relevant.

When searching across languages, researchers should identify equivalent terms in other languages and consider using database-specific language filters to ensure that multilingual sources are captured.

### ***Step 3: Link***

The Link step involves combining the identified terms into a structured Boolean query (Franco et al., 2018). The fundamental principle is straightforward: synonyms and variant terms for the same concept are connected with OR, and distinct concept groups are intersected with AND (Grindlay & Karantana, 2018). The NOT operator should be used sparingly and only when a term introduces substantial, unambiguous noise; its use risks excluding relevant studies that mention the excluded term in a different context.

Parenthetical nesting is essential for controlling operator precedence (Sampson et al., 2009). Without explicit parentheses, most databases process AND before OR, which can produce results that differ fundamentally from the researcher's intent. Every OR group should be enclosed in parentheses, and the overall query structure should be verifiable by reading the parenthetical groupings. Query length itself can be diagnostic: an extremely short query often indicates insufficient synonym coverage (low recall), while an extremely long query with many concept groups may indicate over-decomposition of the research question (low precision with diminishing returns).

The choice of which fields to search is a structural decision as consequential as the choice of operators. Title-only searching (TI) is appropriate when the concept must be central to the paper, not merely mentioned in passing, and is common in bibliometric reviews where the goal is to identify studies that are primarily about the topic. Broader field searching is generally warranted when recall is prioritized, as in systematic reviews. However, composite topic fields require careful attention. In Web of Science, the TS (Topic) field includes Title, Abstract, Author Keywords, and Keywords Plus. Keywords Plus is algorithmically generated from the titles of references cited by each article and can introduce terms that are only tangentially related to the article's actual content. Researchers who want the breadth of topic searching without the uncontrolled expansion of Keywords Plus can decompose the composite field into its component parts, searching (TI OR AB OR AK) instead of TS. This decision should be documented and justified.

### ***Step 4: Translate***

Rigorous literature searching typically requires searching multiple databases to ensure adequate coverage across disciplinary boundaries (Gusenbauer & Haddaway, 2020). However, translating a query from one database to another is not a matter of simply swapping field codes. Field codes that appear equivalent across databases often index different underlying content (Singh et al., 2021).

**Table 1. Cross-database field code mapping**

| Concept | Web of Science | Scopus | PubMed | ERIC |
| --- | --- | --- | --- | --- |
| Title only | TI | TITLE | [ti] | title |
| Abstract only | AB | ABS | [tiab] minus [ti] | abstract |
| Author keywords | AK | KEY | N/A | N/A |
| Broad topic | TS (TI+AB+AK+KW+) | TITLE-ABS-KEY | [tiab] + MeSH | descriptors + title + abstract |

As Table 1 illustrates, the Web of Science Topic (TS) field includes Keywords Plus, while Scopus's nearest equivalent (TITLE-ABS-KEY) does not. This means that the same conceptual search run on both databases will yield results that differ not only in database coverage but in the type of records retrieved. A researcher who searches TS in Web of Science and TITLE-ABS-KEY in Scopus using identical query terms has not conducted equivalent searches, even though the query strings appear identical.

Beyond field code differences, databases impose technical constraints that can silently alter query logic if not anticipated. Some databases limit the number of characters or terms in a search string, forcing researchers to split complex queries in ways that may change the logical structure. Databases differ in how they handle hyphenated terms: "self-efficacy" may or may not match "self efficacy" depending on the database's parsing rules. Wildcard and truncation behavior varies; some databases limit the number of characters a wildcard can expand to, and some do not support certain wildcard positions (e.g., left-hand truncation). British and American spelling variations (e.g., "behaviour" versus "behavior") are handled inconsistently, with some databases auto-expanding and others treating them as distinct terms. Diacritics and special characters may be stripped, transliterated, or matched exactly, depending on the database. When a query must be restructured to accommodate these constraints, researchers should verify that the restructured version returns logically equivalent results and document any deviations (Wohlin et al., 2020).

### *Step 5: Evaluate*

Before finalizing a search strategy, it must be tested and refined (Hausner et al., 2015). The most direct form of evaluation is sensitivity testing: identifying a set of known relevant papers (e.g., landmark studies, recent key publications, or papers identified through preliminary reading) and verifying that the search query retrieves them (Karimi et al., 2010). If known relevant papers are missing from the results, the query likely has gaps in synonym coverage, overly restrictive field codes, or logical errors that need to be addressed.

Precision assessment complements sensitivity testing. Scanning the first several pages of results for the proportion of relevant versus irrelevant records provides a rough but informative indicator of query specificity. If the results are dominated by irrelevant records, the query may be too broad, with OR groups that extend beyond the intended conceptual scope, or the search fields may be too inclusive. Comparing results across field code choices, for example, running the same query with TS versus (TI OR AB OR AK), can reveal the extent to which Keywords Plus introduces noise or adds genuine coverage.

Sampson et al. (2009) developed an evidence-based checklist for peer review of electronic search strategies and identified six elements critical to search quality: accurate translation of research questions into search concepts, correct use of Boolean and proximity operators, appropriate subject headings, correct line-number logic, database adaptation, and proper use of limits and filters. The updated PRESS guideline (McGowan et al., 2016) expanded this framework and recommended that all search strategies undergo peer review before being finalized. Rethlefsen et al. (2015) found that librarian co-authorship was associated with higher-quality reported search strategies in general internal medicine systematic reviews, underscoring the value of expert involvement. Where peer review by an information specialist is not feasible, researchers should, at a minimum, have a colleague independently assess the query for logical errors and gaps.

**Evaluating AI-generated search strings.** When a query has been drafted or assisted by a large language model, the Evaluate step requires additional scrutiny. LLMs can produce plausible-looking queries that contain field codes not recognized by the target database, suggest synonyms that are semantically adjacent but conceptually distinct from the intended terms, or generate term expansions that subtly shift the scope beyond the research question. Researchers should verify that every field code in an AI-generated query exists in the target database, that each suggested synonym falls within the intended conceptual boundaries, and that the query syntax is valid for the specific database interface being used. Li et al. (2020) developed systematic review automation tools for end-to-end query formulation but emphasized that automated outputs still require expert validation. The general principle is that AI tools can accelerate the Identify and Link steps, but the Evaluate step must be performed by the researcher with domain expertise.

### *Step 6: Report*

Transparent reporting of the search strategy is essential for reproducibility and quality assessment (Sampson et al., 2008). At minimum, reporting should include: the complete query string with all Boolean operators, parenthetical groupings, and field codes; the database name and interface version; the date the search was conducted; all language and date range restrictions with justification; any filters or limiters applied; and the number of results returned per database. When queries were adapted across databases, the specific adaptations should be documented, including field code changes, controlled vocabulary adjustments, and any technical constraint workarounds.

If AI tools were used to draft or refine any part of the query, this should be disclosed, along with a description of how the output was validated. Hoang (2025) identified reproducibility as a central criterion in the VALOR framework for evaluating bibliometric reviews, and as discussed in Farooq et al. (2023), PRISMA-S reporting guidelines provide detailed standards for documenting search strategies in systematic reviews. Montazeri et al. (2023) proposed preliminary guidelines for reporting bibliometric reviews, further reinforcing the expectation that search strategies should be documented in sufficient detail for independent assessment. Transparent reporting serves not only the immediate goal of reproducibility but also the broader goal of enabling peer reviewers and readers to independently assess the rigor of the search.

## 5. Applying FILTER Across Review Types

While the FILTER framework provides a general workflow for Boolean search construction, the relative emphasis across steps shifts depending on the purpose of the review.

### *Systematic Reviews*

Systematic reviews prioritize exhaustive recall: the goal is to identify all relevant studies that meet predefined eligibility criteria (Greenhalgh & Peacock, 2005). This priority has implications for every FILTER step. At the Frame step, the date range should typically be unrestricted unless a clear methodological rationale for temporal bounding is provided. Language restrictions should be explicitly justified, as English-only systematic reviews risk excluding relevant evidence from non-Anglophone research traditions. At the Link step, broader field searching (TS or TITLE-ABS-KEY) is generally preferred over title-only searching to maximize recall, though researchers must understand what each composite field includes. At the Translate step, searching multiple databases is essential; reliance on a single database, no matter how comprehensive, cannot guarantee complete coverage. The Evaluate step is particularly rigorous for systematic reviews. Sensitivity testing against known relevant papers should be thorough, and the search should undergo peer review following the PRESS guideline (McGowan et al., 2016). Importantly, Boolean searching alone is rarely sufficient for achieving the recall standards expected of systematic reviews. Complementary methods such as bidirectional citation searching (Hinde & Spackman, 2015), forward and backward snowballing, and hand-searching of key journals supplement the Boolean query and help close gaps that keyword-based searching inevitably leaves.

### *Scoping Reviews*

Scoping reviews aim to map the breadth of a research area rather than to provide an exhaustive accounting of all evidence (Grant & Booth, 2009). This more exploratory purpose allows for greater flexibility in the FILTER steps. At the Frame step, the research question is often broader and less precisely defined than in a systematic review, and date range bounding is more defensible when the goal is to characterize recent developments rather than historical completeness. The Identify and Link steps may involve an iterative process: an initial search maps the landscape, and the resulting literature informs refinements to the query, which is then run again. This iterative cycling through FILTER steps is a feature of the scoping review methodology rather than a sign of inadequate initial planning. At the Evaluate step, the trade-off between comprehensiveness and feasibility is more explicitly acknowledged, and the threshold for acceptable recall may be calibrated to the review's mapping purpose rather than to the exhaustive standards of systematic reviews.

### *Bibliometric Reviews*

Bibliometric reviews pose distinctive challenges for search strategy design because the resulting dataset serves as input to quantitative analyses, including citation analysis, co-citation mapping, keyword co-occurrence networks, and collaboration patterns (Zupic & Čater, 2015). Errors in the search strategy not only affect which studies are included but also propagate through every subsequent analysis, distorting the bibliometric landscape (Donthu et al., 2021).

The Frame step is critical: the query must capture an entire research field without over-inclusion. This requires careful calibration, as a query that is too narrow will produce a map of a subfield rather than the intended field, while a query that is too broad will include records from adjacent fields, diluting the analysis. The choice between TS and TI searching is especially consequential for bibliometric reviews. Searching TS may inflate co-citation networks and keyword co-occurrence maps with papers that are only tangentially related to the field, because Keywords Plus introduces terms derived from cited reference titles rather than from the articles' content. Farooq et al. (2023) and Hoang (2025) both noted that shortcomings in search strategies lead to distorted bibliometric indicators.

Language and geographic bias are also particularly consequential for bibliometric reviews. An English-only, single-database search may produce a map that appears to represent a global research field, but in reality, it reflects Anglophone publishing dominance, potentially marginalizing regional research traditions. The start date is another critical framing decision, as it fundamentally shapes the field’s developmental narrative. (Cabezas-Clavijo et al., 2023) demonstrated the need for tailored quality assessment tools for thematic bibliometric analyses, reinforcing that the Report step should be especially detailed for bibliometric reviews, documenting not only the query and database but also the rationale for all search parameters, as these directly determine the boundaries of the analyzed corpus.

### ***Meta-Analyses***

Meta-analyses impose the most demanding recall requirements of any review type, because missing relevant studies can bias the pooled effect size estimate (Alharbi & Stevenson, 2020). The search strategy for a meta-analysis should typically use an unrestricted date range, as excluding older foundational studies may remove effect sizes that differ systematically from those in more recent work, introducing temporal bias into the synthesis. The Evaluate step must be especially rigorous, with thorough sensitivity testing and, ideally, peer review of the search strategy.

Automated and AI-assisted query tools represent a growing area of support for meta-analytic searching. Scells et al. (2020) proposed a five-step computational framework for automatically formulating Boolean queries for systematic review searches, demonstrating that automated approaches can approximate the performance of manually crafted expert queries. Badami et al. (2022) developed an adaptive search query refinement pipeline using reinforcement learning that optimizes queries based on researcher feedback. These tools can support the Identify and Link steps at scale, but the cautions regarding AI-generated queries articulated in the Evaluate step apply equally: automated query generation should be treated as a starting point for human refinement, not as a finished product.

## 6. Emerging Approaches and Future Directions

The landscape of literature searching is evolving rapidly, driven by advances in natural language processing, machine learning, and information retrieval. Several emerging approaches have the potential to transform how Boolean search strategies are constructed, optimized, and validated.

Automated query formulation represents one of the most active areas of development. Scells et al. (2020) provided a comprehensive comparison of automatic Boolean query formulation methods for systematic reviews, evaluating approaches ranging from conceptual to objective query construction. Their work demonstrated that while automated methods can approximate expert performance, they have not yet achieved the nuanced conceptual understanding that experienced information specialists bring to query design (Hausner et al., 2012). Computational optimization of Boolean queries using genetic algorithms (Husek, Snasel, Neruda, et al., 2005; Husek, Snasel, Owais, et al., 2005) has shown that evolutionary approaches can improve precision and recall by treating query formulation as a multi-objective optimization problem, though these methods have been tested primarily on small-to-medium document collections rather than on the large-scale databases used in review research.

On the infrastructure side, Mohideen et al. (2020) introduced a graph-based indexing technique that captures keyword co-occurrence relationships to evaluate Boolean AND queries more efficiently, achieving substantial improvements in search latency. While this work focuses on database performance rather than on search-strategy methodology, it illustrates the ongoing evolution of the systems in which Boolean queries operate.

The most immediately relevant emerging trend for review researchers is the use of large language models to assist with developing search strategies. LLMs can serve as useful starting points for the Identify step, generating candidate synonyms and alternative phrasings, and for the Link step, drafting initial query structures. However, they introduce risks that the field has not yet developed norms to manage. Hallucinated syntax, in which the model generates field codes or operators that appear correct but do not exist in the target database, is a documented concern. Conceptual drift in synonym selection, where suggested terms are semantically related but fall outside the intended conceptual scope, is more subtle and harder to detect. Perhaps most concerning is the false sense of completeness that a polished-looking AI-generated query can create, potentially discouraging the iterative refinement that the Evaluate step requires. The field would benefit from the development of validation protocols specific to AI-generated search strings and from reporting standards that require disclosure of AI assistance in search strategy construction.

(Schoormann et al., 2018) identified four design principles for software tools that support the construction of rigorous search strategies: process documentation, process guidance, search item identification, and search phrase construction support. These principles remain relevant as tooling evolves and could inform the development of AI-augmented search platforms that integrate LLM capabilities within a structured framework such as FILTER. There is also a need for greater transparency from database providers about how composite search fields are constructed and updated, as well as the technical constraints that affect query logic.

## 7. Conclusion

The quality of any literature review is bound by the quality of its search strategy (vom Brocke et al., 2009). Despite this, search strategies remain among the most under-reported and under-scrutinized elements of review methodology (Yoshii et al., 2009). This paper has presented the FILTER framework as a structured, practical approach to constructing Boolean search strategies applicable across disciplines and review types. The six steps of the framework, Frame, Identify, Link, Translate, Evaluate, and Report, provide a sequential workflow that addresses the most common and consequential sources of search strategy failure.

Through comparative examples, this paper has illustrated how errors in keyword selection, Boolean logic, search field choice, and database adaptation produce qualitatively different types of failure, from biased samples to irreproducible results. The FILTER framework has provided actionable guidelines that address not only the mechanics of query construction but also the often-overlooked decisions about date range, language scope, field code selection, and database-specific constraints that shape the resulting corpus.

This study has several limitations that should be acknowledged. First, the comparative cases in this paper are illustrative rather than exhaustive; they draw on a single example topic and cannot capture the full range of search challenges that arise across different fields and database environments. Second, while this paper addresses the emerging issue of AI-generated search strings, the rapid development of large language models means that the specific risks and capabilities described here may evolve substantially in the near term. Longitudinal research tracking how AI tools affect the quality of search strategy and reporting practices would be valuable. Finally, the framework focuses on Boolean searching as the dominant paradigm; further work is needed to more explicitly integrate the FILTER workflow with complementary search methods, such as citation searching (Hinde & Spackman, 2015), snowballing (Mourão et al., 2020), retraction (Vuong, 2020), and other emerging semantic search approaches.

As AI-assisted tools become increasingly integrated into the search process, the need for structured frameworks like FILTER becomes more, not less, pressing. These tools can accelerate certain steps in the workflow, but they cannot replace the domain expertise and methodological judgment that rigorous search-strategy design requires. The FILTER framework provides a shared vocabulary and workflow for researchers, peer reviewers, and research methods educators to use in constructing, evaluating, and teaching Boolean search strategies. Greater attention to the search strategy, as a methodological contribution in its own right rather than as a procedural formality (Rethlefsen et al., 2015), will strengthen the foundations on which all review research depends.

**Acknowledgment:** This research receives no funding and does not have any potential conflict of interest. During the preparation of this work, the authors used Scite.ai in order to identify relevant research and Grammarly to refine the clarity and readability of the manuscript. After using these tools, the authors reviewed and edited the content as needed and take full responsibility for the content of the publication.

**Declarations:**

Compliance with Ethical Standards / Ethics approval: Not applicable

Funding declaration: The authors have no Funding statements to declare

Competing Interests: The authors have no conflict of interest statements to declare

Data Availability: Not applicable

Consent to participate: Not applicable

Informed Consent for publication: Not applicable